# Covariate support weights for personalised synthetic controls: down-weighting extrapolated counterfactual predictions

Richard Jackson[1], David Hughes[1], Maria Sudell[1], Marta García-Fiñana[1]

[1] Department of Health Data Science, University of Liverpool, Liverpool, UK

Corresponding author: Richard Jackson (richj23@liverpool.ac.uk)

# Abstract

Personalised synthetic controls (PSC) estimate treatment effects by comparing outcomes between an observed cohort of patients with predictions from a counterfactual model (CFM). The reliability of these predictions depends on a well-constructed and validated model. Even here though there may be issues with model extrapolation and of applying the CFM to patients outside the region of support on which they were developed. Here we propose a weighted approach which measures the degree to which a new patient is supported by a CFM based on the covariate distribution of patients on which the original model was built. We propose methods based on both marginal covariate distributions and joint distributions and estimate the primary efficacy parameter using a weighted likelihood. We demonstrate how proximity weighting can in the right scenario reduce potential bias and the impact it has on parameter precision and apply these methods to a comparison of chemotherapies in patients with biliary tract cancer. We recommend where possible that a method of weights based on joint covariate distributions is used and a set of weights based on the geometric mean of marginal weights otherwise.

# Introduction

Accurate modelling of patient data has become a key feature of healthcare data use in both clinical prediction models and causal inference. A good model that predicts outcomes under standard care can act as counterfactual evidence. Patients who received a new treatment can be compared against the model's predictions and this allows treatment effects to be estimated. G-computation and personalised synthetic controls (PSC [1]) both use models in this way.

In both settings, models must be shown to be reliable. Whilst internal and external validation tools are recommended [2], these typically evaluate the accuracy of a model across an entire population. The practical application of models however is less concerned with average performance than they are to personalised predictions. In areas such as for PSC in particular, we are less interested in a model's average performance and more concerned as to whether a model provides a well calibrated prediction for individual patients.

For any model, there is no guarantee that the population on which it is generated will match the population to which it is applied. In a clinical prediction setting, we can report prediction intervals as an alternative to confidence intervals to account for this. In a causal inference setting this becomes a problem of overlap and exchangeability.

When justifying the use of a model to produce counter-factual evidence, there are two related questions which arise. Firstly, whether the model is appropriate for the setting? for example whether the outcome definition, treatment pathway and temporal period match. Secondly, does the model support the patients it is being applied to? Even well-performing models developed on large populations may predict poorly for patients who differ from that population. As a patient's covariates move away from the development data, the model's predictions depend increasingly on its assumed functional form and less on observed information [3].

Here our principal concern is to use the profile of model covariates to determine support and to investigate methods to measure and account for this in a causal inference analysis.

However, support is a matter of degree. Patients at the edge of the development data are partially supported, while those far from it are effectively unsupported, so that predictions for them rest on extrapolation alone.

Restricting inference to regions of common support is well established in causal inference. Trimming is a routine step in propensity score analysis [4]; Crump et al. [5] proposed trimming patients with extreme propensity scores. Li & Greene [6] and Li, Morgan & Zaslavsky [7] instead proposed matching weights and overlap weights, which down-weight rather than discard patients with poor overlap, and in doing so change the target population to one in which both treatments are well represented [8,9].

Outside causal inference, Shimodaira [10] showed that when a model is mis-specified, weighting the log-likelihood by the ratio of target to sample covariate densities reduces bias for predictions in the target region. All methods require individual-level data from both the control and treated population. The premise of PSCs however is that a model for the control group is sufficient, and no training data are available. To our knowledge, no method measures how well an individual patient is supported in this context where only the summary exists for who the model was developed on.

PSC use a parametric model, termed the counterfactual model (CFM), developed on patients who received a comparator treatment, to predict the outcomes that patients in a new data cohort (DC) would have had under the comparator treatment [1]. A likelihood comparison introduces a parameter to then measure systematic deviation of observed outcomes from CFM predictions.

As with all causal inference methods, PSCs are dependent on assumption of overlap between the population used to generate a model and the observed cohort. In their current form PSCs assign equal weight to each patient's likelihood contribution regardless of whether that patient's covariates are typical of the CFM development sample. Extrapolation beyond the support of a model can impact both the accuracy and precision of any estimate.

We propose to measure the support a CFM provides for each patient in a data cohort, computed from summary statistics of the development data rather than individual-level records. We introduce measures based on marginal distribution where standard summary statistics (means, standard deviations and category proportions) are available, details which are typically reported in a table of baseline characteristics. A joint measure additionally uses the covariance matrix of the model's covariates where this is available. These support measures are converted into weights for a weighted PSC likelihood, which down-weights patients for whom the CFM's predictions rely on extrapolation.

Section 2 reviews PSC and defines the support weights, the weighted likelihood and the estimand. Section 3 presents the simulation study. Section 4 describes the clinical application in biliary tract cancer. Section 5 discusses the findings, limitations and recommendations.

# Methods

## Personalised Synthetic Controls

The premise for Personalised Synthetic Controls (PSC) is that the user is in possession of a model which can produce counterfactual evidence for how a patient who received an experimental treatment would have performed had they received the control. We assume that underlying control data are not available and only the CFM. This is a statistical model based on parameters $\gamma$ and data $D^C = (X^C, Y^C)$ where $X^C$ are patient covariates and $Y^C$ are the patient outcomes. A developed model then relates $Y^C$ to some model $\psi(X^C, \gamma)$ which defines some function dependency on covariates $X^C$ with the aim of predict outcomes for future patients.

The overall aim when using PSC is to then compare a new Data Cohort (DC) against this model and to measure the difference. Ultimately if the DC represent a new/experimental treatment we wish to derive a treatment effect which takes account of both the error in the DC and the CFM. Define the DC as a new set of j=1,…,n observations with data $D_j = (X_j, Y_j)$. We use the CFM to generate predicted outcomes $\widehat{Y}_j = \psi(X_j, \gamma)$ and then compare these predicted outcomes against those observed, $Y_j - \widehat{Y}_j$. In Jackson et al. [1] a likelihoodbased approach was taken to measure this quantity with the form of the likelihood being determined by the underlying model.

Generally, a parameter $\beta$ is introduced to describe the difference between the predicted and observed outcomes. A likelihood is then formed which combines patient outcomes, covariates and model parameters as $L(Y_j|X_j, \gamma, \beta)$. Evaluation of this likelihood over the new population allows us to estimate the systematic deviation between the new cohort and the model expectations.

$$\prod_{n_j} L(Y_j|X_j, \gamma, \beta)$$

Estimation is provided through a sampling process which ensures model uncertainty is incorporated into the estimation and places this in the context of causal inference. However, this estimation assumes that for each new observation, $D_j$, the model can accurately estimate the expected patient outcome $\widehat{Y_j}$ . Where there is poor overlap between $D^C$ and $D_j$ this assumption may not hold.

We propose here to amend estimation by first evaluating the overlap between $X_j$ and $X^C$ and using this to develop a weight, w, which can be used to fit a weighted likelihood:

$$\prod_{n_j} L(Y_j|X_j, \gamma, \beta)^{w_j}$$

The rationale is that patients who are well supported by the CFM should retain full weight, ($w_j = 1$), whereas those who are not receive a reduced weight. Weights are bounded in [0, 1], so by definition $\sum_{n_j} w_j \leq n_j$. This is a weighted likelihood in the sense of Hu & Zidek [11] and results in a weighted likelihood that almost always contains less information than the unweighted likelihood. Here the weights differ to balancing weights such as those used in propensity-score analysis as the weights are not renormalised to sum to n, so the sum of weights directly reports the information retained.

Intuitively the CFM provides reliable information on the outcome under the comparator, Y(0) | X = $X_j$, only where its development population contains patients with covariates similar to $X_j$. We refer to this as the supported region, S. Outside of S counterfactual outcomes are determined by the functional form of the model rather than by observed control data [3], and the treatment effect is identified only with assumptions surrounding model extrapolation.

Let $\beta(x)$ denote the conditional log hazard ratio comparing outcomes between a CFM and a DC. Unweighted PSC targets an average of $\beta(x)$ over the treated data cohort, analogous to an average treatment effect in the treated (ATT) population. Support-weighted PSC instead targets a weighted ATT, in which the data-cohort covariate distribution is tilted by the support weight w. Refer to this as $\beta_W$ and define

$$\beta_W = \frac{\int \beta(x)\mathrm{w(x)}f_{DC}(x)\delta x}{\int \mathrm{w(x)}f_{DC}(x)\delta x}$$

This is the tilting-function construction of Li, Morgan & Zaslavsky [7], applied to the treated cohort alone. When w(x) is an indicator of S, $\beta_W$ is a conditional ATT (CATT) for X in S. When $\beta(x)$ is constant, $\beta_W = \beta$ for any choice of weights, and weighting affects only precision.

We assume that the individual-level data used to develop the CFM are not available, but that summary statistics of its covariates are. This is reflective of the intended use of PSC. Two methods are based on marginal distributions. For each covariate, the mean and standard deviation of continuous covariates and the proportions in each category of categorical covariates, which is the information in a typical table of baseline characteristics. Method 3 (joint) additionally needs the covariance matrix of the CFM design matrix, including correlations between covariates. This is rarely published but can be supplied as standard model output from any developers.

In effect the methodology presented here aims to fill a gap by estimating to what effect some new observation can be considered supported by a predictive model and we are asking how much should patient j contribute to inference on $\beta$, given how representative $\mathrm{X_j}$ is of the reference population ($X^C$)?

## Support weights

Three methods for estimating support weights are proposed. Methods 1 and 2 are based on marginal distributions and are dependent on standard summary statistics whereas Method 3 is based on the joint distribution and requires a variance-covariance matrix for estimation.

### *Marginal Weights*

For a new patient $j$ with k covariates define $x_j = (x_{j1}, \ldots, x_{jk})$ and marginal support $s_{jk}(x_{jk})$ for each covariate k:

$$s_{jk}(x_{jk}) = \begin{cases} \Pr(x_{ij} = X_k^C) & \text{if } k \text{ is categorical} \\ 2 \min \left(F_k(x_{jk}), 1 - F_k(x_{jk})\right) & \text{if } k \text{ is continuous} \end{cases}$$

where $F_j$ is the Gaussian CDF with mean and standard deviation taken from the CFM summary statistics. Note in both cases the support depends upon the covariate distribution observed in the fitted model. For categorical covariates, support is the proportion of the development population in the patient's category. In the continuous analogue of $s_{jk}$ computes the cumulative density depending on which tail of the distribution $x_{jk}$ lies. For both the categorical and continuous scale $s_{jk} \in [0, 1]$ which allows us to combine estimation over both data types

### Marginal Geometric Mean (MGM) weights

For an observation j, estimate the geometric mean of all marginal supports to provide a measure of ‘average support’ across all covariates

$$\bar{s}_j = \left( \prod_{k=1}^{K} s_{jk}(x_{jk}) \right)^{1/K}$$

Then formally define weights as $w_j^{(\mathrm{GM})} = \min\left(1, \frac{\bar{s}_i}{\tau}\right)$ which ensures that the maximum weight a patient can contribute is 1.

## Minimum marginal support (MMS)

The minimum marginal support (MMS) approach considers that a patient is only supported as far as its weakest marginal support and defines weights as

$$\mathrm{s}_j^{min} = \min_k s_{jk}(x_{jk})$$

Similarly, also define weights by $w_j^{(\mathrm{MMS})} = \min\left(1, \frac{\mathrm{s}_j^{min}}{\tau}\right)$.

Here both marginal weighting methods are scaled based on a reference level $\tau$. This acts as a calibration marker for the user to define what constitutes adequate support. To understand this parameter, consider a model developed on a single binary covariate, sex, with 75:25 split between males and females in the development set. A new patient being male would have a support of $s_j = 0.75$ whereas a female would have support $s_j = 0.25$. Intuitively we are more confident of the model's prediction for males as there were a greater number of males in the model development set.

When determining a weight, a decision is required to what extent we consider new patients to be supported by the model. A proposed $\tau = 0.5$ is set as a pragmatic convention. Here this scaling factor can be interpreted as meaning that a new observation would have to be supported by half of the development dataset to have full (w= 1) support. Here then the concept of ‘support’ retains a subjective element as a patient with a small sj may still be well supported if the model was built on a large database.

### Joint distribution support

Joint distributional support aims to incorporate the correlation that may exist between covariates as opposed to their marginal distribution. This is based on the design matrix $z_j \in \mathbb{R}^k$ which can be constructed from the continuous covariates in X and dummy coded factors for categorical covariates. Here the design matrix, Z, can be compared against the model data based on the vector of means, $\mu$, and variance-covariance matrix, $\Sigma$, to estimate the squared Mahalanobis [12] distance:

$$Q_j = \left(z_j - \mu\right)^\top \Sigma^{-1} \left(z_j - \mu\right)$$

Here $Q_j$ then gives the distance an observation $x_j$ is from the centre of the covariate distribution to fit the model. This is transformed into weights for analysis using

$$s_j^{\text{joint}} = P\left(Q \geq Q_j\right) = 1 - F_k^{\chi^2}\left(Q_j\right)$$

Where $F_k^{\chi^2}\left(Q_j\right)$ is the cumulative Chi-square distribution with p degrees of freedom where p is the number of design-matrix columns. Similarly to the marginal distributions, the support is scaled: $w_j^{(\text{joint})} = \min\left(1, \frac{s_j^{joint}}{\tau}\right)$. The joint weight therefore measures how far a patient lies from the covariate centroid, accounting for correlation between covariates, relative to the distances observed in the data used to develop the CFM.

## Model weight comparison

To help visualise the impact of the three weighting methods, consider figure 1 which represents two continuous covariates used in the fitting of a predictive model. We identify 4 new points which represent new observations the model is to apply to. Observation 1 is clearly supported and 2 retains within the model support but is towards the extremities of the model populations. Observation 3 (joint extreme) is in the clear extremes of both model covariates and Observation 4 lies in the extremity of one covariate ($X_1$) but not the second ($X_2$). Included in figure 1 are density estimates of each point for both marginal distribution and the joint distribution. Note that these estimates are based on the covariate parameters estimated from the covariates used in fitting the predictive model (e.g. means, standard deviations and covariance matrix), information that is readily obtainable but not automatically provided for fitted models in practice.

*Figure 1. Illustrative support for four new observations under a bivariate CFM covariate distribution.*

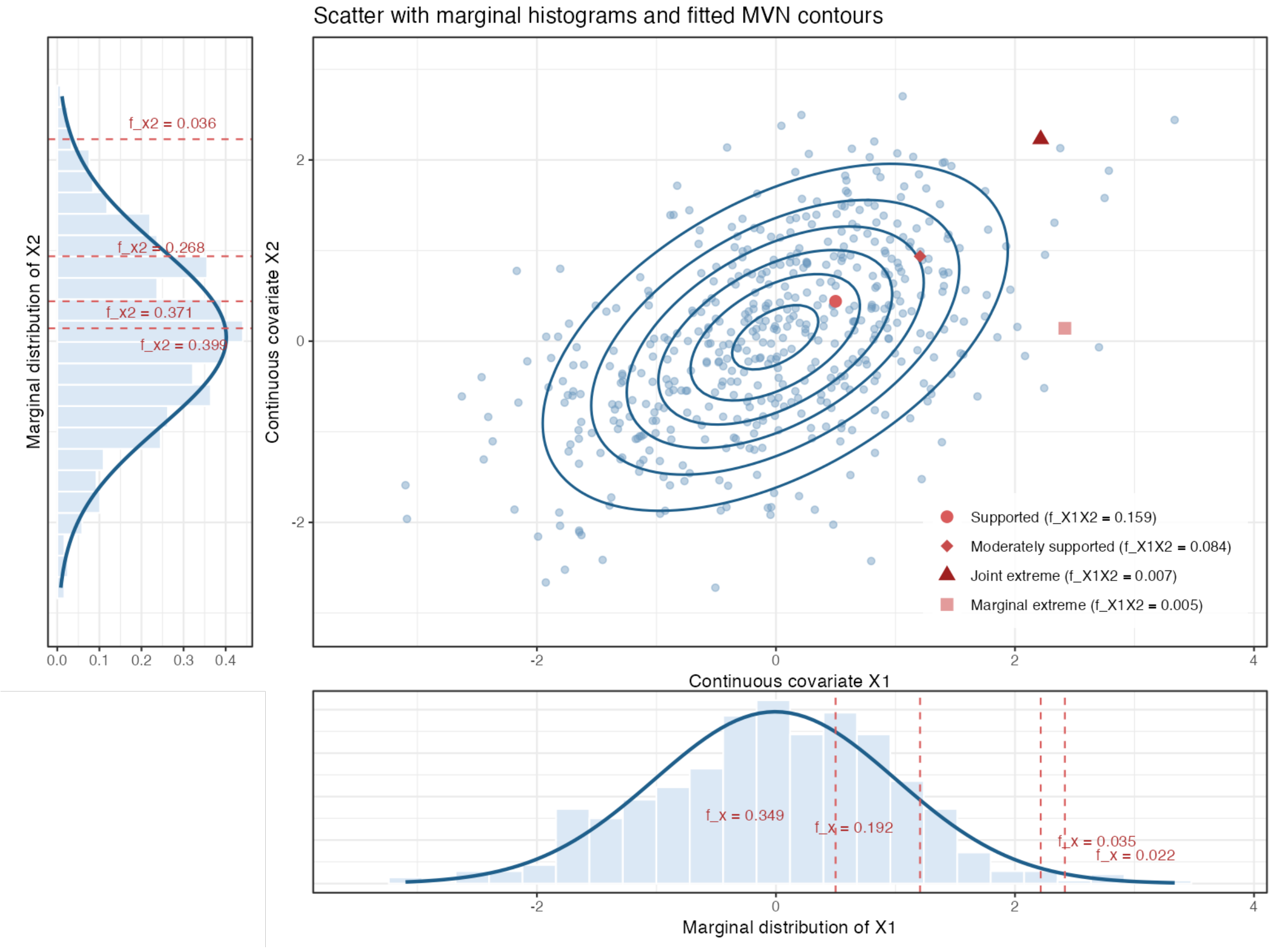

To support Figure 1, Table 1 shows the weights derived for each point. All weights use tau = 0.5 and are limited to a maximum of 1. The supported observation (1) receives full weight under all three methods. The moderately supported observation (2) receives weights from 0.460 (marginal minimum) to 0.915 (joint). The joint extreme (3) receives a very low weight under all three methods (0.079 or less). For the marginal extreme (4), the marginal minimum (0.033) and joint (0.051) methods give small weights, so this observation would contribute little to the likelihood, whereas the geometric mean gives a larger weight (0.246) because the second covariate is well supported.

*Table 1. Densities, support measures and support weights ($\tau = 0.5$) for the four observations in Figure 1.*

| **Observation** | $f_{x1}$ | $f_{x2}$ | $f_{x1,x2}$ | $s_{x1}$ | $s_{x2}$ | $Q_j$ | $w_i^{(GM)}$ | $w_i^{(min)}$ | $w_i^{(\text{joint})}$ |
| --- | --- | --- | --- | --- | --- | --- | --- | --- | --- |
| 1. Supported | 0.349 | 0.371 | 0.159 | 0.617 | 0.689 | 0.281 | 1.000 | 1.000 | 1.000 |
| 2. Mod. supported | 0.192 | 0.268 | 0.084 | 0.230 | 0.368 | 1.563 | 0.582 | 0.460 | 0.915 |
| 3. Joint extreme | 0.035 | 0.036 | 0.007 | 0.028 | 0.028 | 6.467 | 0.056 | 0.056 | 0.079 |
| 4. Marginal extreme | 0.022 | 0.399 | 0.005 | 0.016 | 0.920 | 7.345 | 0.246 | 0.033 | 0.051 |

## Simulation Study

A simulation study is presented with the aim of demonstrating the performance of each weighting strategy in several scenarios. In line with Personalised Synthetic Controls methodology, we assume at the outset that the new cohort represents some new treatment. We consider two broad scenarios, one with a constant treatment effect where the effect of the new treatment is consistent outside the support of the model. The second approach assumed some treatment effect heterogeneity. Here it is assumed the treatment effect is constant within the support of the model but diverges outside the support of the model.

The overall aim is to determine whether covariate support weights computed from the counterfactual model (CFM) reference distribution can;

1. Recover the treatment effect in the covariate region where the CFM is supported even when the data cohort (DC) contains extrapolated observations
2. Observe the reduction in information and precision that each weighting strategy produces.

We provide a summary of the study design and parameters.

## Data Generation

Simulation populations are generated for the control and experimental populations separately. Scenarios are generated with both 5 and 10 covariates with a mixture of continuous, binary and three-level factors. Continuous covariates are drawn from a multivariate normal distribution (correlation 0.6 between x1 and x2, 0.2 otherwise), and categorical covariates are generated conditionally on the continuous covariates so that all covariates are correlated.

In all cases only x1 and x2 differ between the CFM and data-cohort populations, so additional covariates add dimensions without changing the extrapolation mechanism. A linear predictor combining all covariates is used to simulate time-to-event outcomes from an exponential distribution with administrative censoring. Full parameter values and code to generate the data are given in the supplementary material.

Data for the experimental group include the addition of a treatment effect, beta. Under a constant treatment effect, we assume $\beta_0$ = log(0.75) throughout. Under scenarios that explore heterogenous treatment effects, we define a scenario where the treatment effect is constant within the support of the CFM but diverges outside of this region. This divergence is based on the first two continuous covariates (x1, x2); specifically define

$$z_i = \frac{x_{1i} + x_{2i}}{\sqrt{2}}$$

We simulate a heterogeneous treatment effect as

$$\beta_i = \begin{cases} \beta_0, & z_i \leq z_{\text{cut}}, \\ \beta_0 + \gamma_{\text{out}}(z_i - z_{\text{cut}}), & z_i > z_{\text{cut}}. \end{cases}$$

Here $\gamma_{\text{out}}$ controls the rate of divergence and $z_{\text{cut}}$ defines the point at which we no longer assume that new observations are supported by the CFM. We use values of $\gamma_{\text{out}} = -0.35$ and $z_{\text{cut}} = 2.5$ for the purposes of the simulation study.

The main aim of the simulation is the ability to recover $\beta_0$, being the treatment effect within the supported region. Outside the supported region, a treatment effect that differs from $\beta_0$ cannot be distinguished from error in the CFM's counterfactual predictions as both appear as a deviation between observed and predicted outcomes.

For each run of the simulation study 1000 patients are drawn from the control population and develop a CFM. A further 300 patients are drawn from the experimental population to act as the DC. We use the psc.r package to fit personalised synthetic controls which uses an MCMC procedure with a burn-in of 500 and 2000 draws to draw the posterior distribution. We consider 3 scenarios with good, moderate and poor overlap (Supplementary Figure S1 shows the distribution of z in the CFM and data-cohort populations under each scenario). We evaluate each run in terms of the amount of information used (defined as $\sum w_j$), the estimated treatment effect and standard error and simulation summaries of bias and coverage.

## Results

The results for the simulation study using a constant treatment effect are included in Table 2. In all scenarios the unweighted method retains the full information of the dataset. Whilst the simulation retains low levels of bias through each simulation scenario the impact is to reduce the coverage to a level of 0.67 in the ‘poor overlap’ scenario. This is a feature of retaining full weight for observations unsupported by the model. Each of the weighting methods have varying impacts on the amount of information that is removed from the analysis with the marginal geometric mean consistently the most modest and the marginal minimal approach consistently the most severe. In terms of the number of covariates, scenarios with a larger number of covariates are associated with some reduction in coverage for moderate and poor overlap scenarios.

The marginal minimal approach consistently has coverage above 95% and in the poor overlap scenario reduces the effective sample size to just 17.3 observations with 5 covariates (13.6 with 10 covariates) suggesting this is an overly stringent approach.

*Table 2: Simulation results for the Constant Treatment Effect*

| Overlap | Method | 5 Covariates | | | | 10 Covariates | | | |
|---|---|---|---|---|---|---|---|---|---|
| | | **Mean $\hat{\beta}$** | **Bias** | **Cov.** | **sum(w)** | **Mean $\hat{\beta}$** | **Bias** | **Cov.** | **sum(w)** |
| **Good** | Unweighted | -0.299 (0.065) | -0.011 | 0.904 | 300 | -0.304 (0.067) | -0.016 | 0.904 | 300 |
| | Marginal geometric mean | -0.298 (0.074) | -0.01 | 0.936 | 233.8 | -0.304 (0.074) | -0.016 | 0.935 | 241.1 |
| | Marginal minimum | -0.298 (0.102) | -0.01 | 0.97 | 124.3 | -0.307 (0.126) | -0.019 | 0.985 | 84.5 |
| | Joint | -0.297 (0.071) | -0.01 | 0.915 | 257.9 | -0.303 (0.072) | -0.015 | 0.917 | 250.6 |
| **Moderate** | Unweighted | -0.3 (0.064) | -0.012 | 0.883 | 300 | -0.301 (0.065) | -0.013 | 0.857 | 300 |
| | Marginal geometric mean | -0.302 (0.077) | -0.014 | 0.925 | 214.7 | -0.301 (0.075) | -0.014 | 0.9 | 229.5 |
| | Marginal minimum | -0.304 (0.109) | -0.016 | 0.978 | 108.1 | -0.307 (0.132) | -0.019 | 0.986 | 74.6 |
| | Joint | -0.301 (0.072) | -0.013 | 0.91 | 243.2 | -0.301 (0.074) | -0.013 | 0.892 | 238.3 |
| **Poor** | Unweighted | -0.294 (0.061) | -0.006 | 0.675 | 300 | -0.305 (0.062) | -0.017 | 0.621 | 300 |
| | Marginal geometric mean | -0.301 (0.125) | -0.013 | 0.956 | 75.7 | -0.308 (0.096) | -0.02 | 0.845 | 126.6 |
| | Marginal minimum | -0.33 (0.272) | -0.042 | 0.994 | 17.3 | -0.348 (0.31) | -0.06 | 0.994 | 13.6 |
| | Joint | -0.299 (0.114) | -0.012 | 0.924 | 88.9 | -0.309 (0.108) | -0.021 | 0.879 | 99.8 |

The scenarios which assume that the treatment effect diverges outside the range of the CFM are included in Table 3. Here where there is good overlap, this divergence should have minimal effect and results are similar to those with the constant treatment effect.

Where there is only moderate overlap we can see that the unweighted approach begins to produce notable bias (-0.034/-0.044 in this case) which the weighting approaches do protect against to some degree although not eradicating completely. The joint CDF reduced this bias and retained good levels of coverage with a substantial proportion of the population retained (242.8 and 238.4 for 5 and 10 covariates respectively) . The marginal minimum approach here is the approach which best protects against bias but with a severe reduction in information (107.7 and 74.6 here). In terms of the number of covariates, there is a reduction in coverage for the poor overlap scenarios only.

The poor overlap scenario arguably here represents a situation where inference is not appropriate due to the lack of overlap and the assumption of heterogeneous treatment effects. As a result, bias here is severe and though the marginal geometric mean and joint CDF approaches offer some mitigation it is still greater than what would be considered acceptable for any estimator. The marginal minimal approach retains reasonable bias but at the expense of the vast majority of information. This results in excessively large standard errors and a coverage rate of 0.99.

*Table 3. Simulation results for the Heterogeneous Treatment Effect scenarios*

| Overlap | Method | 5 Covariates | | | | 10 Covariates | | | |
|---|---|---|---|---|---|---|---|---|---|
| | | **Mean $\hat{\beta}$** | **Bias** | **Cov.** | **sum(w)** | **Mean $\hat{\beta}$** | **Bias** | **Cov.** | **sum(w)** |
| **Good** | Unweighted | -0.304 (0.066) | -0.016 | 0.904 | 300 | -0.31 (0.066) | -0.022 | 0.87 | 300 |
| | Marginal geometric mean | -0.299 (0.074) | -0.011 | 0.93 | 233.9 | -0.305 (0.074) | -0.018 | 0.908 | 241 |
| | Marginal minimum | -0.299 (0.07) | -0.011 | 0.977 | 124.4 | -0.306 (0.126) | -0.018 | 0.987 | 84.4 |
| | Joint | -0.299 (0.102) | -0.011 | 0.918 | 258.2 | -0.306 (0.073) | -0.018 | 0.907 | 250.2 |
| **Moderate** | Unweighted | -0.322 (0.065) | -0.034 | 0.831 | 300 | -0.332 (0.066) | -0.044 | 0.821 | 300 |
| | Marginal geometric mean | -0.302 (0.077) | -0.015 | 0.916 | 214.3 | -0.317 (0.075) | -0.029 | 0.9 | 229.6 |
| | Marginal minimum | -0.302 (0.072) | -0.012 | 0.971 | 107.7 | -0.309 (0.132) | -0.021 | 0.977 | 74.6 |
| | Joint | -0.3 (0.109) | -0.014 | 0.889 | 242.8 | -0.315 (0.073) | -0.027 | 0.883 | 238.4 |
| **Poor** | Unweighted | -0.748 (0.066) | -0.46 | 0.007 | 300 | -0.768 (0.066) | -0.48 | 0.006 | 300 |
| | Marginal geometric mean | -0.483 (0.129) | -0.195 | 0.684 | 75.5 | -0.606 (0.1) | -0.318 | 0.155 | 126.3 |
| | Marginal minimum | -0.434 (0.116) | -0.076 | 0.99 | 17.1 | -0.398 (0.312) | -0.11 | 0.993 | 13.6 |
| | Joint | -0.364 (0.274) | -0.146 | 0.755 | 88.8 | -0.501 (0.111) | -0.213 | 0.507 | 99.7 |

## Clinical application – Biliary Tract Cancer

We apply the method to first-line chemotherapy for advanced biliary tract cancer, comparing gemcitabine plus oxaliplatin (GEMOX) with the standard of care, gemcitabine plus cisplatin (GemCis), using international multicentre real-world data. The CFM was developed on patients who received GemCis, and the data cohort comprises patients who received GEMOX. An initial comparison using PSC has been published and showed a survival advantage for patients receiving GemCis [13].

The GemCis CFM is a flexible parametric [14] survival model with three internal knots on the log-time scale. Covariates were selected by backward elimination from 18 candidate prognostic factors in patients with complete data, using a penalty of 4 per parameter; albumin was not considered because its effect clearly violated proportional hazards. The selected model includes covariates for performance status, disease extent, previous adjuvant therapy, haemoglobin and log(CA19-9 + 1) fitted on 534 GemCis patients. Of 512 GEMOX patients with usable survival data, 354 (317 deaths) had complete data on the CFM covariates and form the data cohort. Figure 2(a) shows overall survival in the GEMOX cohort alongside the survival predicted by the CFM for the same patients had they received GemCis. Figure 2(b) compares the covariate distributions in the CFM development data and the GEMOX cohort. The GEMOX cohort had more metastatic disease (84% vs 73%) and fewer patients with previous adjuvant therapy (2% vs 6%), while the distributions of haemoglobin and log(CA19-9 + 1) overlapped closely.

Results for the unweighted analysis and the three weighting procedures are given in Table 4. In contrast to the poor-overlap simulation scenarios, most GEMOX patients were well supported by the CFM: under the joint weight 264 of the 354 patients (75%) received full weight, and those most heavily down-weighted were predominantly patients with a performance status of 2 or more or with previous adjuvant therapy, both of which are uncommon in the CFM development data. The sum of the weights was 316 for the marginal geometric mean, 298 for the joint weight and 165 for the marginal minimum. Because the loss of information was modest, the weights had little effect on the estimated hazard ratio, which moved slightly towards one as support was enforced more strictly, with slightly wider intervals.

Given the availability of the variance covariance matrix, we concentrate on the joint weight procedure as the primary weighted analysis. The unweighted analysis gave a hazard ratio for GEMOX relative to GemCis of 1.18 (95% credible interval 1.00 to 1.40) and the joint-weighted analysis 1.16 (0.97 to 1.40). All analyses point to poorer survival with GEMOX, consistent in direction with the published comparison, although every 95% interval included 1. Because the GEMOX cohort was well supported by the CFM, the weighted analyses indicate that this conclusion is not driven by patients for whom the CFM must extrapolate.

*Table 4. Overall survival hazard ratios (95% credible intervals) for GEMOX versus GemCis, unweighted and with each support weight*

| Method | sum(w) | HR |
| --- | --- | --- |
| **Unweighted** | 354 | 1.18 (1.00, 1.40) |
| **Marginal geometric mean** | 316 | 1.17 (0.99, 1.39) |
| **Marginal minimum** | 165 | 1.14 (0.93, 1.41) |
| **Joint** | 298 | 1.16 (0.97, 1.40) |

# Discussion

Overlap is a key requirement for the reliable use of causal inference methods and a necessary component of conditional exchangeability. PSC rely on a statistical model to act as counterfactual evidence, and that model itself must be free of structural bias and used in appropriate circumstances. We propose support weights which measure how well each patient is represented in the data used to develop the CFM. Patients who are not well supported are then discounted. Where models are not supported, any inference from them relies on extrapolation and the assumptions of the underlying model and not the information on which they are constructed. The aim of the weights here then is to discount information where there is a lack of overlap with the counterfactual model. The impact is to remove information from any estimation and with the impact of reducing bias at the cost of precision about the sample size.

Introducing weights into the estimation necessarily has a direct impact in the causal estimand. The result is a Conditional Average Treatment effect of the Treated (CATT) with the condition itself being a measure of overlap. We have shown that when the treatment effect is constant both the weighted and unweighted target the same quantity and any loss in information results in an effect only on precision. Where the treatment effect does vary based on the model support the weighting approach can protect against that bias. The exception to this being scenarios where there is little or no overlap between the treated and control populations in which case this is not a method to induce support where none exist.

*Figure 2: Evaluation of GEMOX versus GemCis in biliary tract cancer. (a) Kaplan-Meier estimate of overall survival in the GEMOX data cohort (n = 354), the survival predicted by the GemCis CFM for the same patients (shaded band: 95% interval from CFM parameter uncertainty). (b) Covariate distributions in the CFM development data (GemCis, n = 534) and the GEMOX data cohort: waffle plots show patient counts for categorical covariates; for continuous covariates the CFM density is shown above and the data-cohort density below the axis.*

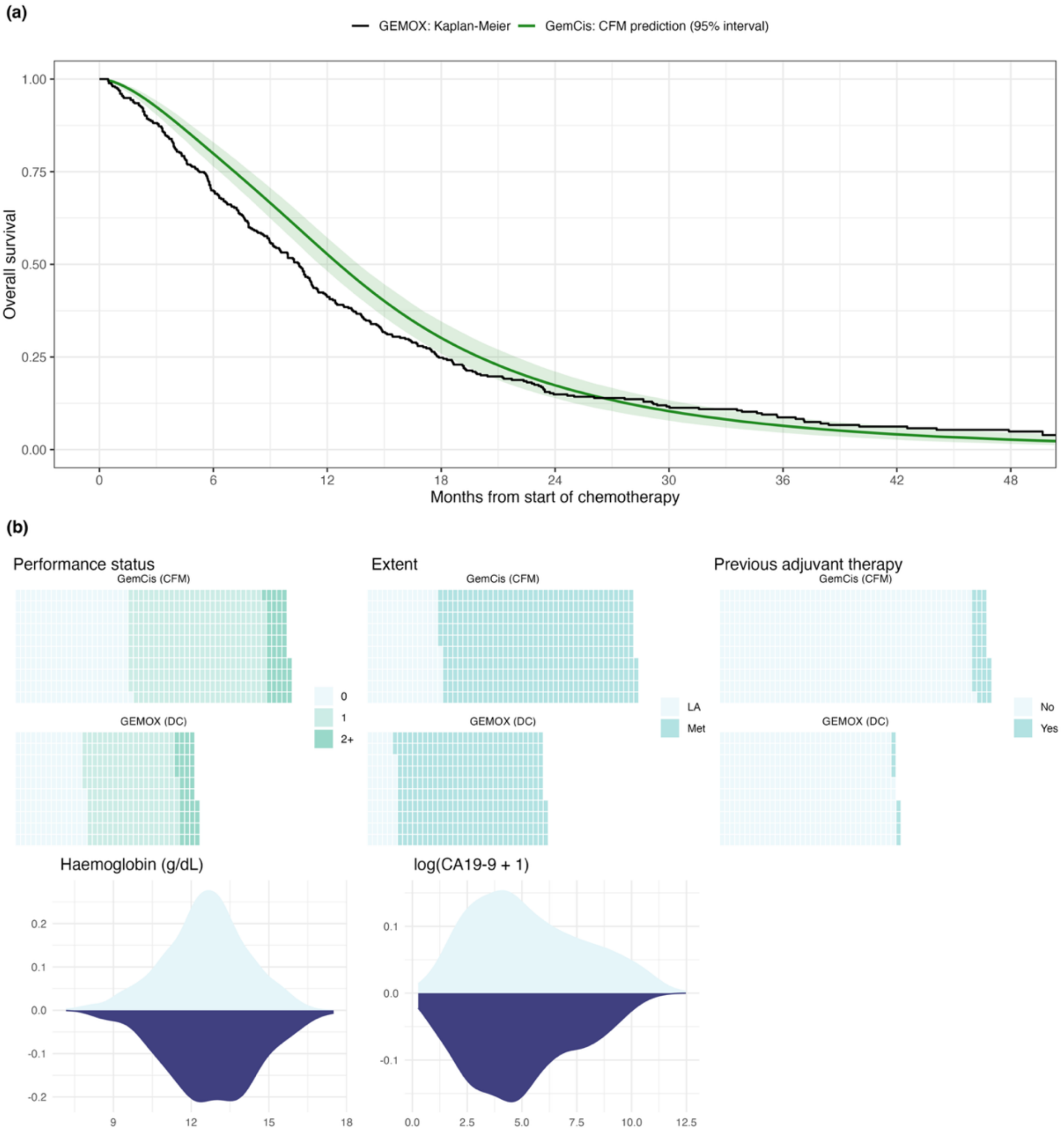

Weights are generated using the covariate structure of the underlying model as a basis. Importantly it is assumed that the underlying sufficient statistics detailing the covariate structure are available as opposed to the training data themselves. Three approaches to generating weights are proposed based on both marginal and joint distributions. Recommendations are to pre-specify a single primary weighting method rather than comparing or pooling methods. Where the CFM developers provide the covariance matrix of the model's covariates, the joint weight (Method 3) is preferred because it accounts for correlation between covariates. It should be noted that the development and use of CFM models within the psc.R package ensures inclusion of the covariance matrix to facilitate the use of the joint weighting method.

Where only a table of baseline characteristics is available, the marginal geometric-mean weight (Method 1) is a reasonable alternative. The marginal minimum weight (Method 2) is highly conservative and is best used as a sensitivity analysis. Each of the methods presented also includes a scaling factor $\tau$ which we propose to set at 0.5 which essentially gives a patient full weight when they are supported by half or more of the developmental data. In practice however this parameter may depend on the context of use as models developed on very large populations may consider new patients to be supported with lower thresholds. Alongside the weighted estimate, the distribution of weights and the sum of weights relative to n should be reported as a diagnostic of overlap: a small sum of weights indicates that much of the data cohort lies outside the CFM's support and that the CFM may not be suitable for that cohort.

When applied properly, the weights protect against lack of overlap in parts of the population, but they cannot correct for overlap where none exists. The weights themselves describe the degree of overlap between populations.

In the simulation, weighting introduced no meaningful bias when the treatment effect was constant, and under poor overlap it raised coverage from 0.68 (unweighted) to 0.92 with the joint weight, at the cost of retaining around 30% of the information. When the treatment effect diverged outside the CFM's support, the unweighted estimate was severely biased under poor overlap (bias −0.46) as expected by design. Here weighting reduced this bias in proportion to the information it discarded. Some residual bias in this scenario still exists which reflects that firstly this is a scenario (poor overlap) where caution should be applied to any inference. Secondly it gives a clear indication to the bias/variance trade-off as the sample size decreases and the 95% credible intervals widen.

In the biliary tract cancer application, most GEMOX patients were well supported by the GemCis CFM (264 of 354 received full joint weight), and the weighted hazard ratios (1.14 to 1.18) were close to the unweighted estimate of 1.18, indicating that the apparent survival disadvantage with GEMOX is not driven by patients for whom the CFM must extrapolate.

The weighted likelihood whilst restricting the potentially damaging issue of model extrapolation do still hold limitations in their current form. First, the marginal weights assume Gaussian continuous covariates and the joint weight a multivariate normal design. Applications which allow alternative distributional forms and empirical distributions are being explored here. Model covariates that are bounded, zero-inflated or ordinal need further work.

Further support is measured by relative frequency and does not depend on the size of the development sample. Here a category held by 10% of 5,000 patients receives the same support as one held by 10% of 50. There is some user flexibility in the definition of the $\tau$ parameter which can be adapted to each scenario but needs some care in how it is used.

Prediction models are increasingly reused as counterfactual evidence, either as PSC [1]or as an application in G-computation. The question of whether a model supports the patients to whom it is applied deserves the same attention as its overall validation. Support weights offer a simple, transparent way to answer that question from the summary information that accompanies a published model, and we encourage model developers to report the covariate means and covariance matrix needed to make full use of them.

## Data availability

Simulation code and synthetic data sufficient to reproduce the simulation study are available at [GitHub/richjjackson]. Individual-level biliary tract cancer data cannot be shared because of data-sharing agreements with the contributing centres. Summary results needed to interpret the clinical application are reported in the manuscript and tables.

## Code availability

Methods are implemented in the psc.R package (https://github.com/richJJackson/psc). Analysis scripts for the simulation study at the GitHub repo detailed above

## Ethics

The biliary tract cancer analysis used de-identified real-world data previously assembled for prognostic modelling and comparative evaluation; ethics approvals and data-access arrangements for those source studies are described in Edeline et al. [13]. No new patient contact or identifiable data collection was undertaken for this methodological paper. The simulation study used only synthetic data.

## Competing interests

The authors declare that they have no competing interests.

## Author contributions

RJ conceived the study, developed the methods, conducted the analyses and drafted the manuscript. DH, MS and MGF contributed to the methodological development, interpretation of results and critical revision of the manuscript. All authors approved the final version.

# Supplementary Material

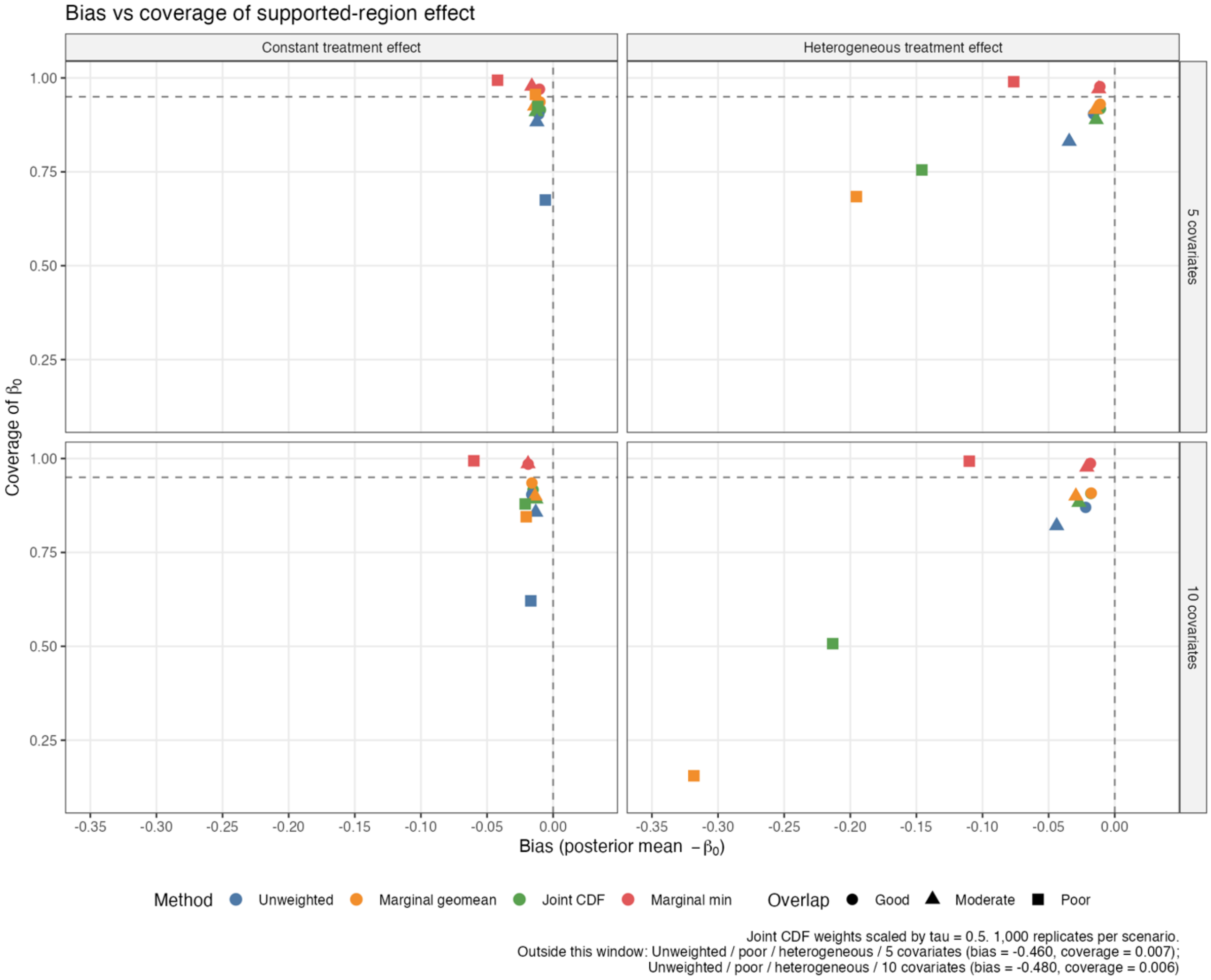